%% file: eucap2027_rotated_dipole_array_v04.tex
\documentclass[conference,a4paper]{IEEEtran}
\usepackage{amsmath,amssymb,bm}
\usepackage{graphicx,booktabs,cite,url}
\usepackage{placeins,balance}
\usepackage{tikz}
\usepackage[normalem]{ulem}
\usetikzlibrary{arrows.meta}
\graphicspath{{figures/}}
\newcommand{\uv}[1]{\hat{\bm #1}}
\title{Compact Rotated-Wire Parasitic Composites\\for Enhanced-Gain Circularly Polarized Radiation\\from a Single-Fed Straight Dipole}
\author{\IEEEauthorblockN{Eli Inzelbuh and Ariel Epstein}
\IEEEauthorblockA{Andrew and Erna Viterbi Faculty of Electrical and Computer Engineering\\
Technion--Israel Institute of Technology, Haifa, Israel\\
eli.in@campus.technion.ac.il; epsteina@ee.technion.ac.il}}
\begin{document}
\maketitle
\begin{abstract}
A simple feed and restricted antenna volume are prerequisites for compact directional links employing circularly polarized (CP) radiation, widely used in satellite communication and  sensing applications. Herein, we propose a configuration and a suitable analytical model that achieve this goal through judicious design of a set of parasitic thin wires, loading a standard single-fed straight dipole antenna. Conversion of the linearly-polarized fields from the source dipole to the desired CP waves is obtained by adjusting the transverse orientation of the passive wires, while their spatial distribution suppresses back-radiation and increases directivity. The formulation captures well all mutual interactions within such a wire-dipole complex, further enabling impedance matching utilizing dedicated reactive center-loads. Overall, simultaneous co-tuning of the passive wire parameters yields a compact single-fed constellation with enhanced CP realized gain. These results, validated using full-wave simulations, showcase the efficacy of analytically modeled rotated-wire constellations for developing compact directional single-fed CP antennas.
\end{abstract}

\vskip0.5\baselineskip
\begin{IEEEkeywords}
circular polarization, single feed, straight dipole, mutual impedance, parasitic antennas,
analytical modeling.
\end{IEEEkeywords}

\section{Introduction}
\label{sec:introduction}
Circularly polarized (CP) signals play a central role in a wide range of modern electromagnetic systems, serving satellite communication terminals \cite{Zhang2023}, ground-station reception in airborne telemetry links \cite{RibeiroFilho2017}, and wireless sensing applications \cite{Bilgic2013}, to name a few. Compatible CP handedness reduces polarization mismatch from relative platform roll \cite{Toh2003}, while polarization selectivity can help mitigate multipath fading \cite{Li2022}. When these advantages are paired with the need for directional radiation in a confined space, they call for compact antennas that can be fed by a simple single port. In particular, several applications in the sub-6~GHz 5G band may call for such solutions, e.g. for vehicular communication \cite{Srivastava2026} or for RF energy-harvesting receivers \cite{Singh2019}.

When considering small directive antennas, the concept of superdirectivity often comes up. In the classical size-based sense, superdirectivity refers to directivity above the normal estimate for a given electrical size; however, bandwidth, dissipation and matching limitations generally constrain its practical realization \cite{Harrington1960}. Reviewing previously established solutions, one may identify variations on classical patch antennas as a relevant design, potentially providing broad bandwidth \cite{Li2022}; nonetheless, but their overall compactness (in terms of enclosing sphere) is often limited by the need to install a ground plane to ensure their operation. As an alternative, Huygens sources explored in recent years avoid a large backing plane by combining sophisticated electric and magnetic resonant structures to obtain high directivity \cite{Tang2017}; notwithstanding, even with these specialized nontrivial geometries, maintaining high CP realized gain with good axial ratio across a significant bandwidth is still a challenge.

More recently, a line of work examining the suitability of arrangements of simple parallel dipoles -- either individually excited (phased end-fire arrays) or utilizing a single-fed dipole surrounded by parasitic reactively loaded wires -- as potential compact directive radiators have yielded several demonstrations of linearly-polarized antennas \cite{Lynch2024,Lynch2025,Konstantinou2025}. These reports emphasize realized gain enhancement (as opposed to focusing on directivity alone), utilizing analytical network models leveraging mutual coupling between the various elements to form a reliable synthesis scheme accounting for the large number of degrees of freedom in the ultimate distributed device. These can be considered a part of a broader family of composed solutions proposed lately, relying on a complex of simple passive straight-wire or rod scatterers excited by a single emitter to effectively shape radiation patterns \cite{Capers2024} or near fields \cite{Chang2024}. While such single-fed loaded-wire constellations show promise as a platform for versatile antenna engineering, the considered parallel-dipole-based configurations are limited in their polarization diversity, exclusively radiating linearly-polarized waves. Very recently, a similar single-feed architecture for CP radiation was suggested \cite{Psychogiou2026}; however, it relies on a crossed-dipole element for excitation, somewhat reducing the concept's attractiveness in terms of design simplicity.

In this paper, we present a path to alleviate this source complexity, proposing a single-fed rotated-wire parasitic composite for high-gain CP radiation, composed solely of simple straight (possibly-loaded) wires. Near-field coupling induces currents on the rotated wires, producing orthogonal field components essential for CP wave generation, controlled by the rotation angle sequence (as in chiral configurations \cite{Zhao2012}). By judiciously distributing the wires along the end-fire axis before and after the source, backward radiation can be suppressed. Augmenting previously presented models \cite{Orfanidis2016,Lynch2024,Lynch2025} to account for arbitrary transverse orientation of the wires \cite{Richmond1975}, mutual and self impedance can be evaluated analytically -- and, in turn, all induced currents, determining the near fields and radiation pattern -- forming the basis for an effective synthesis methodology of the entire composite. In particular, it enables co-tuning of the parasitic wire lengths, their position, transverse orientations, and reactive loads, as to simultaneously promote impedance matching and directive CP radiation, jointly yielding a high-realized-gain antenna without resorting to full-wave optimization whatsoever. We demonstrate the efficacy of our scheme by devising a four-element composite ($N=3$ parasitic wires) at $\approx3.5$ GHz, validated via general-purpose full-wave solvers to reach peak LHCP realized gain of $7.30$ dBic with an axial ratio (AR) of $1.46$ dB within an enclosing sphere of electrical radius $ka_\mathrm{sph}=2.37$. The validated analytical formulation thus provides a solid and versatile framework for tailored polarization synthesis in compact ground-plane-free simple-wire constellations, potentially reconfigurable through dynamically tunable reactive loads.

\section{Theory}
\label{sec:theory}
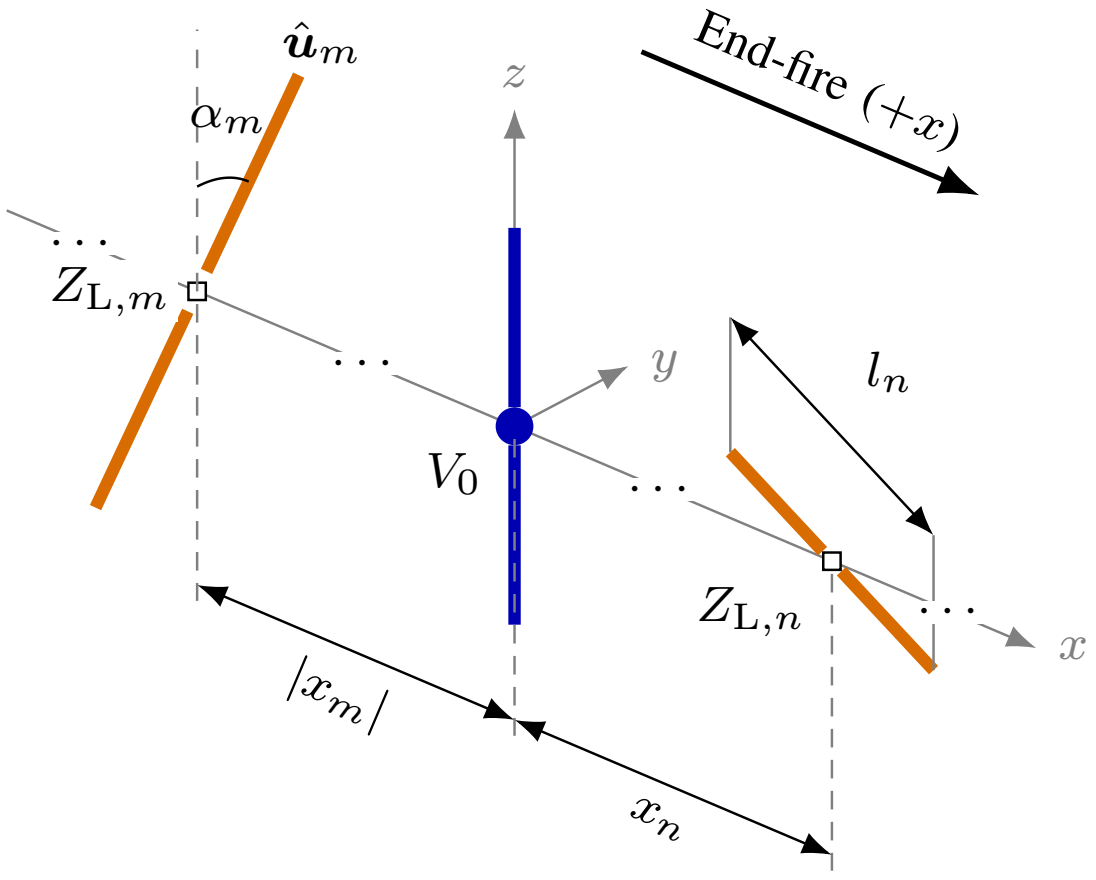
\begin{figure}[t]
\centering
\resizebox{0.84\columnwidth}{!}{\input{conceptual_array_v04}}
\caption{Physical configuration of the considered single-fed parasitic wire composite antenna. The source (driven, blue) and parasitic (passive, reactively loaded, orange) wires have their centers on the $x$-axis, and may feature independent transverse rotation angles to facilitate polarization conversion. 
}
\label{fig:concept}
\end{figure}

We consider $M=N+1$ thin cylindrical wires distributed along the $x$ axis in free space (permittivity $\epsilon_0$ and permeability $\mu_0$), with the $n$th wire centered at $\bm r_{\mathrm{c},n}=(x_n,0,0)$, featuring a radius of $a_n$ and length $l_n=2h_n$ (Fig.~\ref{fig:concept}). Importantly, as discussed in Section \ref{sec:introduction}, each wire may possess a different orientation with respect to the $z$ axis, given by
\begin{equation}
\uv{u}_n=(0,\sin\alpha_n,\cos\alpha_n),\qquad n=0,\ldots,N,
\label{eq:direction}
\end{equation}
where $\alpha_n$ is the rotation angle measured from $+z$ toward $+y$. The 0th wire (blue), located at the origin and oriented parallel to the $z$ axis ($x_0=\alpha_0=0$), is the driven source of this antenna complex, fed by a time-harmonic voltage source of amplitude $V_0$ at its center ($e^{j\omega t}$ dependency is assumed and suppressed, where $f=\omega/(2\pi)$ is the operating frequency); the remaining wires (orange) are passive, and may be loaded by reactive elements $Z_{L,n}=jX_n$ at their centers (for the $n$th wire), as a means to control the induced currents and thereby the overall radiation pattern. Note that these parasitic wires may be positioned along either side of the feed, corresponding to different signs of $x_n$. We define the wave impedance and wavenumber, respectively, as $\eta=\sqrt{\mu_0/\epsilon_0}$ and $k=\omega\sqrt{\mu_0\epsilon_0}$.

Naturally for such axial configurations, to promote high directivity, we seek to enhance end-fire radiation (towards $+x$) \cite{Altshuler2005}.
In addition, while the considered degrees of freedom should, in principle, enable arbitrary polarization control via judicious choice of wire orientation, we focus herein on generating an LHCP main beam, consistent with the applications in mind (Section \ref{sec:introduction}).

To both these ends, we begin by formulating the analytical relations that tie a given composite configuration to its radiation pattern, polarization properties, and impedance matching as a function of frequency. Once such a forward model is obtained, inverse resolution tools can be employed to devise an optimal design that would simultaneously maximize realized gain and polarization purity across the band. Clearly, both near- and far-field properties of the radiating system would be determined by the currents evolving on each of the wires; thus, the main goal of the forward model analysis is to evaluate these driven and induced current distributions. For wires whose lengths $l_n$ are not too far from half a wavelength, we found empirically that the sinusoidal current profile forms a good approximation to this distribution; correspondingly, we stipulate the currents on the $n$th wire at the coordinate $s_n$ along its (potentially rotated) axis as \cite{Orfanidis2016}
\begin{equation}
i_n(s_n)=I_{0n}\sin[k(h_n-|s_n|)],\qquad s_n\in[-h_n,h_n].
\label{eq:current_profile}
\end{equation}
Here $I_{0n}$ is the sinusoidal current amplitude  and we further define $I_n$ as the current at the terminals of the $n$th wire, 
\begin{equation}
I_n=I_{0n}\sin(kh_n).
\label{eq:terminal_current}
\end{equation}

\begin{figure}[t]
\centering
\resizebox{0.84\columnwidth}{!}{%
\begin{tikzpicture}[x={(1cm,-0.35cm)},y={(0.65cm,0.4cm)},
  z={(0cm,1cm)},font=\small,>=Latex]

\pgfmathsetmacro{\sa}{sin(25)}
\pgfmathsetmacro{\ca}{cos(25)}
\pgfmathsetmacro{\sb}{sin(55)}
\pgfmathsetmacro{\cb}{cos(55)}
\pgfmathsetmacro{\zs}{1.3*cos(55-25)}
\coordinate (O) at (0,0,0);
\coordinate (C) at (3.2,0,0);
\coordinate (P) at (3.2,{1.3*\sb},{1.3*\cb});
\coordinate (A) at (0,{\zs*\sa},{\zs*\ca});
\draw[gray,dashed] (O) -- (C) node[midway,below] {$x$-axis};
\draw[blue!75!black,line width=1.8pt]
  (0,{-1.55*\sa},{-1.55*\ca}) -- (0,{1.55*\sa},{1.55*\ca});
\draw[orange!85!black,line width=1.8pt]
  (3.2,{-1.7*\sb},{-1.7*\cb}) -- (3.2,{1.7*\sb},{1.7*\cb});
\draw[blue!75!black,dashed,->]
  (0,{1.55*\sa},{1.55*\ca}) -- (0,{2.05*\sa},{2.05*\ca})
  node[above] {$\uv{u}_n$};
\draw[orange!85!black,dashed,->]
  (3.2,{1.7*\sb},{1.7*\cb}) -- (3.2,{2.2*\sb},{2.2*\cb})
  node[above] {$\uv{u}_m$};
\draw[black,->,line width=0.9pt] (O) -- (P)
  node[midway,below] {$\bm r_{mn}$};
\draw[teal!75!black,->,line width=1.1pt] (O) -- (A)
  node[midway,left] {$z_{mn}\uv{u}_n$};
\draw[violet!80!black,->,line width=1.1pt] (A) -- (P)
  node[midway,above] {$\bm\rho_{mn}$};
\fill (O) circle (1.5pt) node[left=5pt] {$\bm r_{\mathrm{c},n}$};
\fill (C) circle (1.5pt) node[below right=3pt] {$\bm r_{\mathrm{c},m}$};
\fill (A) circle (1.5pt) node[above left=3pt] {$A$};
\fill (P) circle (1.7pt) node[right=5pt] {$P_m(s_m)$};
\path (C) -- (P) node[midway,right=3pt] {$s_m$};
\node[blue!75!black,anchor=east] at (0,{-1.0*\sa},{-1.0*\ca})
  {Wire $n$\quad};
\node[orange!85!black,anchor=west] at
  (3.2,{-1.15*\sb},{-1.15*\cb}) {\quad Wire $m$};
\end{tikzpicture}%
}
\caption{Illustration of the mutual impedance evaluation procedure formulated in \eqref{eq:Zport} and \eqref{eq:local} (oblique view). The sinusoidal current on wire $n$ generates the field evaluated at $P_m(s_m)$ on wire $m$; $A$ is the orthogonal projection of that point onto the axis of wire $n$, decomposing the displacement vector $\bm r_{mn}$ to its axial $z_{mn}\uv{u}_n$ and radial $\bm \rho_{mn}$ components.}
\label{fig:local_coordinates}
\end{figure}
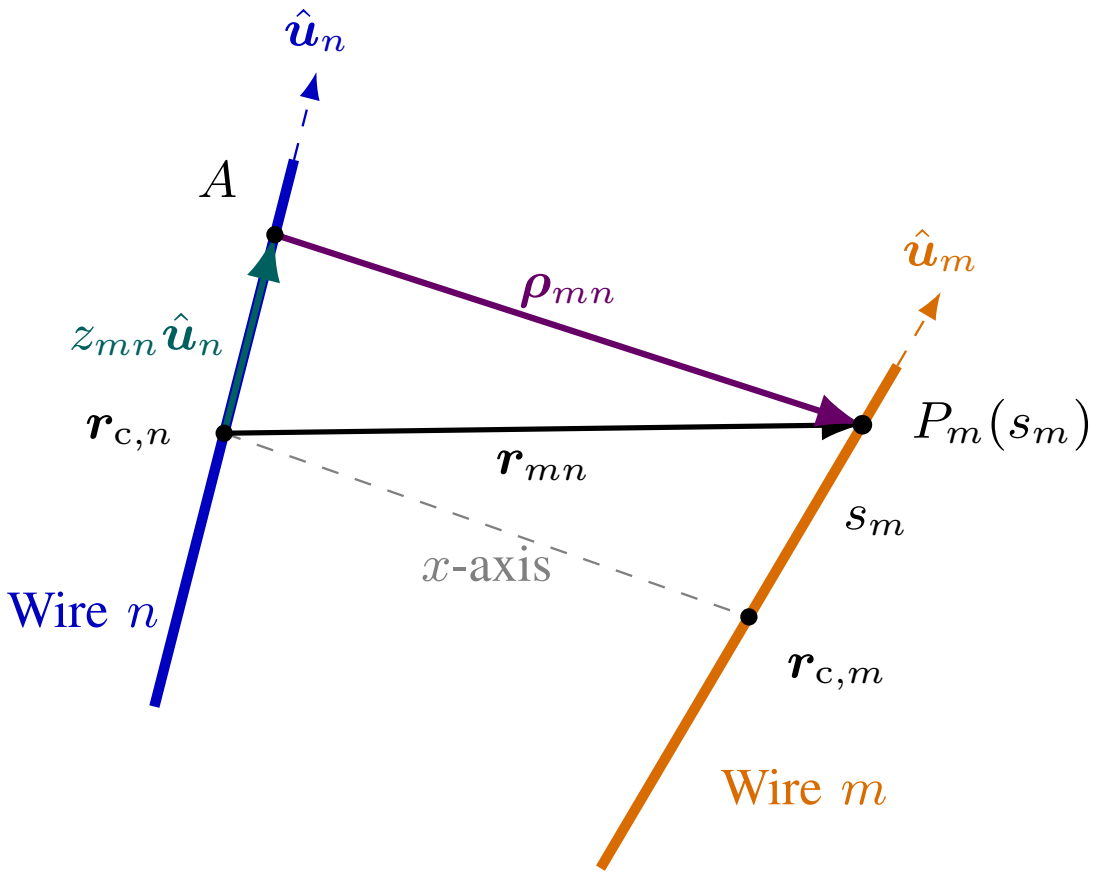

With these definitions established, we proceed to evaluate the self and mutual impedances for a given composite, which would enable resolution of the corresponding terminal currents. For a pair of wires in such a reciprocal scenario, the indices of which are $n$ and $m$ -- not necessarily parallel (see Fig.~\ref{fig:local_coordinates}) -- the mutual impedance $Z_{mn}=Z_{nm}$ can be obtained by employing the reciprocity-based receiving-voltage integral formulation  \cite{Richmond1975,Orfanidis2016}. Within this framework, the mutual impedance is given by the projection of the field applied by wire $n$ (when excited by unit terminal current) on the current distribution evolving on wire $m$ (normalized to unit terminal current), reading \cite{Richmond1975,Orfanidis2016}
\begin{align}
Z_{mn}&=\frac{j\eta}{4\pi\sin(kh_{n})\sin(kh_{m})}
\notag\\[-2pt]
&\!\!\!\!\!\!\!\!\!\!\!\!\times\int_{-h_{m}}^{h_{m}}\sin[k(h_{m}-|s_{m}|)]
\left(c_{mn}S_{mn}-d_{mn}Q_{mn}\right)ds_{m},
\label{eq:Zport}
\end{align}
where $S_{mn}(s_m)$ and $Q_{mn}(s_m)$, respectively,  correspond (up to a factor) to the electric field components parallel to the ("source") $n$th wire axis $\uv{u}_n$ and perpendicular to it $\uv{\rho}_{mn}(s_m)$, as recorded at the various points $s_m$ along the $m$th wire ("receiver"). Since the wires are not necessarily parallel to one another, either of these source field components may induce currents on the receiver, depending on their projection on the $m$th wire induced current trajectory $\uv{u}_m$, namely, $c_{mn}=\uv{u}_{m}\cdot\uv{u}_{n}$ and $d_{mn}(s_{m})=\uv{u}_{m}\cdot\uv{\rho}_{{mn}}(s_{{m}})$.

To provide explicit expressions for these parameters governing \eqref{eq:Zport}, we may define for each such a pair of wires a source-local coordinate system, the origin of which is at $\bm r_{\mathrm{c},n}$, featuring (Fig.~\ref{fig:local_coordinates})
\begin{align}
\bm r_{mn}(s_{m})&=\bm r_{\mathrm{c},m}+s_{m}\uv{u}_{m}-\bm r_{\mathrm{c},n},
\notag\\ z_{mn}(s_m)&=\bm r_{mn}(s_{m})\cdot\uv{u}_{n}, \notag\\
\!\!\!\mathrm{and,\,for\,}n\neq m,\quad\bm\rho_{mn}(s_m)&=\bm r_{mn}(s_{m})-z_{mn}(s_m)\uv{u}_{n},
\label{eq:local}
\end{align}
as the displacement from the source center to the receiving point and its axial and radial projections, respectively. With these, the electric field "proxy" components of \eqref{eq:Zport} can be written as
\begin{align}
S_{mn}(s_m)&=G_{mn}^{-}(s_m)+G_{mn}^{+}(s_m)-2\cos(kh_{n})G_{mn}^{0}(s_m),\notag\\
Q_{mn}(s_m)&=(z_{mn}(s_m)-h_{n})G_{mn}^{-}(s_m)/\rho_{mn}(s_m)\notag\\
&\!\!\!+(z_{mn}(s_m)+h_{n})G_{mn}^{+}(s_m)/\rho_{mn}(s_m)\notag\\
&\!\!\!-2z_{mn}(s_m)\cos(kh_{n})G_{mn}^{0}(s_m)/\rho_{mn}(s_m)
\label{eq:nearfields}
\end{align}
by which the projection of the applied electric field on the induced current axis reads
\begin{align}
\uv{u}_{m}\cdot\bm E_{n}(s_m)&=\notag\\
&\!\!\!\!\!\!\!\!\!\!\!\!\!\!\!\!\!\!\!\!\!\!\!\!\!\!\!\!=-\dfrac{j\eta I_{0n}}{4\pi}\left[c_{mn}S_{mn}(s_m)-d_{mn}(s_m)Q_{mn}(s_m)\right]
\label{eq:electricfield}
\end{align}
with the free-space impedance kernels $G_{mn}^{p}$ of \eqref{eq:nearfields} defined following \cite{Orfanidis2016}
\begin{align}
\!\!\!\!\!\!G_{mn}^{p}&=\frac{e^{-jkR_{mn}^{p}}}{R_{mn}^{p}},&\!\!\!\!\!\!\!&p=0,-,+,\notag\\
\!\!\!\!\!\!R_{mn}^{\pm}&=\sqrt{\rho_{mn}^2+(z_{mn} \pm h_{n})^2},&\!\!\!
R_{mn}^{0}&=\sqrt{\rho_{mn}^2+z_{mn}^2}.
\label{eq:kernel}
\end{align}
As a reference, it can be verified that when the $n$th and $m$th wires are parallel $\uv{u}_{m}=\uv{u}_{n}\Rightarrow (c_{mn}=1) \wedge (d_{mn}=0)$, reducing \eqref{eq:Zport} to the familiar parallel-wire mutual impedance expression \cite{Orfanidis2016}.

To obtain the complementary expression for the self-impedance of the $n$th wire (in essence, its input impedance in the absence of the other wires), we follow \cite{Orfanidis2016} once again, and use the source field evaluated on its own cylindrical surface in the projection integral \eqref{eq:Zport}. Specifically, for the $n$th wire, we complement \eqref{eq:local} by defining $\rho_{nn}(s_n)=a_n$, by which $Z_{nn}$ is given as a particular case of \eqref{eq:Zport} with $m=n$; the finite radius regularizes the self term.

Finally, the induced terminal currents on the individual wires $\bm I=[I_0,\ldots,I_N]^T$  are obtained from the resulting loaded-wire network relations \cite{Harrington1967,Orfanidis2016}:
\begin{equation}
(\bm Z+\bm Z_{\mathrm{L}})\bm I=V_0\bm e_0
\label{eq:network}
\end{equation}
with $Z_{mn}$ composing the impedance matrix $\bm Z$, the excitation vector is $\bm e_0=[1,0,\ldots,0]^T$, and the parasitic-wire load impedances\footnote{While the formalism is applicable without change to any type of load $Z_{\mathrm{L},n}=jX_n$, we restrict ourselves herein to either strictly-inductive [$X_n(\omega)=\omega L_n\in\mathbb{R}$] or capacitive [$X_n(\omega)=-1/(\omega C_n)\in\mathbb{R}$] loads, striving to simplify the composite realization while keeping loss to minimum.} forming
$\bm Z_{\mathrm{L}}=\operatorname{diag}(0,Z_{\mathrm{L},1},\ldots,Z_{\mathrm{L},N})$.

Thus, for given wire-composite configuration and operating frequency $f$, resolving the currents via \eqref{eq:network} enables evaluation of the main CP antenna parameters, which we seek to enhance in the frame of our synthesis procedure. In particular, the input impedance is given by $Z_{\mathrm{in}}=V_0/I_0$, which determines the impedance matching quality of the device. Considering the standard characteristic impedance of $Z_0=50~\Omega$ for the feeding transmission line, we may subsequently find the reflection coefficient seen from the $0$th wire terminals via
\begin{align}
S_{11}=\Gamma&=\frac{Z_{\mathrm{in}}-Z_0}{Z_{\mathrm{in}}+Z_0}
\label{eq:S11}
\end{align}
forming the first parameter we wish to enhance ($=$minimize).

Next, to evaluate the radiative properties of the antenna, we calculate the far fields from the current distribution defined by the resolved $\bm I$ of \eqref{eq:network} in conjunction with the sinusoidal current profile \eqref{eq:current_profile} of each of the wires $n\in[0,N]$. For a given far-field observation point $\bm r = (r,\theta,\phi)$, integrating over the latter gives the array radiation vector, reading \cite{Orfanidis2016}
\begin{align}
\bm F(\theta,\phi)&=\sum_{n=0}^{N}e^{jk\uv{r}\cdot\bm r_{\mathrm{c},n}} \frac{2I_{0n}}{k}
\frac{\cos(kh_n\cos\psi_n)-\cos(kh_n)}{\sin^2\psi_n}\uv{u}_n
\label{eq:far_element}
\end{align}
where $\cos\psi_n=\uv{r}\cdot\uv{u}_n$, related to the radiative electrical field via $\bm E=-jk\eta [e^{-jkr}/(4\pi r)] \bm F$.
With the stated time convention, the LHCP and right-hand CP (RHCP) components $F_{\mathrm{L},\mathrm{R}}$ and intensities $U_{\mathrm{L},\mathrm{R}}$ are given, respectively, by\cite{Toh2003,Orfanidis2016}
\begin{align}
F_{\mathrm{L}}=\frac{F_\theta-jF_\phi}{\sqrt{2}},\,
F_{\mathrm{R}}=\frac{F_\theta+ jF_\phi}{\sqrt{2}},\,
U_{\mathrm{L},\mathrm{R}}=\frac{\eta k^2}{32\pi^2}|F_{\mathrm{L},\mathrm{R}}|^2.
\label{eq:CP}
\end{align}
The total radiated power and partial directivities follow as \cite{Orfanidis2016}
\begin{equation}
P_{\mathrm{rad}}=\int_{4\pi}U\,d\Omega,\qquad
D_{\mathrm{L},\mathrm{R}}=\frac{4\pi U_{\mathrm{L},\mathrm{R}}}{P_{\mathrm{rad}}},
\label{eq:directivity}
\end{equation}
where $U=U_{\mathrm{L}}+U_{\mathrm{R}}$ and $d\Omega=\sin\theta\,d\theta\,d\phi$. 

Equations \eqref{eq:far_element}-\eqref{eq:directivity} allow assessment of the other two antenna parameters that should be monitored in order to ensure high-quality CP performance, namely, the axial ratio (AR) \cite{Toh2003}
\begin{align}
\mathrm{AR}_{\mathrm{dB}}=20\log_{10}\left(\frac{1+e}{1-e}\right),\,
e=\frac{\min(|F_{\mathrm{L}}|,|F_{\mathrm{R}}|)}{\max(|F_{\mathrm{L}}|,|F_{\mathrm{R}}|)},
\label{eq:AR}
\end{align}

which should be minimized, and the LHCP realized gain \cite{Orfanidis2016}
\begin{equation}
G_{\mathrm{real},\mathrm{L}}=(1-|\Gamma|^2)D_{\mathrm{L}},
\label{eq:realized}
\end{equation}
derived from \eqref{eq:S11} and \eqref{eq:directivity} under the assumption of low-loss wires and reactive loads, to be maximized over the band.

Altogether, \eqref{eq:terminal_current}-\eqref{eq:realized} form a complete analytical forward model for the problem at hand, enabling calculation of the reflection coefficient, axial ratio, and realized gain of a given rotated-wire constellation with reactive loads, as a function of frequency. Correspondingly, in our proposed synthesis scheme, we leverage it to solve the inverse design problem: identifying the wire positions, lengths, rotation angles, individual loads, and the corresponding optimal operating frequency $f_0$ (within the band of interest), which yield the best LHCP antenna performance ($S_{11}$, AR, and $G_{\mathrm{real,L}}$) while minimizing the enclosing sphere volume.

\section{Results and Discussion}
\label{sec:results}
\begin{figure}[!t]
\centering
\includegraphics[width=0.8\columnwidth]{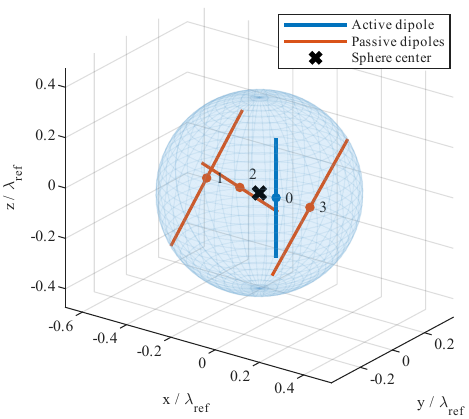}
\caption{Rotated-wire parasitic composite antenna for high-realized-gain LHCP radiation, as devised in Section \ref{sec:results}. The four-wire design features $N=3$ passive loaded wires (orange), with prescribed transverse rotations with respect to the driven dipole (blue). The minimal enclosing sphere of the entire complex is shown as well, with its center denoted by the X marker.}
\label{fig:geometry}
\end{figure}

To demonstrate the methodology developed in Section \ref{sec:theory}, we utilize it to design a rotated-wire parasitic composite of $N+1=4$ wires with enhanced CP realized gain. To this end, we harness the effective analytical model [\eqref{eq:S11}, \eqref{eq:AR}, and \eqref{eq:realized}] to execute a multi-objective search over the design space (search bounds as in Table~\ref{tab:search_bounds}), attempting to maximize LHCP realized gain within a minimal enclosing sphere radius $a_{\mathrm{sph}}$, while ensuring a common bandwidth satisfying $S_{11,\mathrm{dB}}\leq-10$~dB and $\mathrm{AR}_{\mathrm{dB}}\leq3$~dB. The resultant antenna configuration is depicted in Fig. \ref{fig:geometry}, with the optimal parameters listed in Table \ref{tab:geometry} [$\lambda_{\mathrm{ref}}=c/(3.5~\mathrm{GHz})=85.655$~mm]; the electrical size of the antenna at the optimal operating frequency ($f_0=3.485$ GHz) is $ka_{\mathrm{sph}}=2.37$ .

\begin{table}[t]
\caption{Design Degrees of Freedom and Search Bounds}
\label{tab:search_bounds}
\centering
\footnotesize
\setlength{\tabcolsep}{4pt}
\begin{tabular}{@{}lcrr@{}}
\toprule
Variable & Count & Minimum & Maximum\\
\midrule
$f_0$ (GHz) & 1 & 3.005 & 3.995\\
$l_0/\lambda_{\mathrm{ref}}$ & 1 & 0.38 & 0.68\\
$l_n/\lambda_{\mathrm{ref}}$, $n\geq1$ & $N$ & 0.35 & 0.72\\
$x_n/\lambda_{\mathrm{ref}}$, $n\geq1$ & $N$ & $-0.45$ & 0.45\\
$\alpha_n$ (${}^\circ$), $n\geq1$ & $N$ & $-90$ & 90\\
$X_n(f_0)$ ($\Omega$), $n\geq1$ & $N$ & $-400$ & 400\\
\bottomrule
\end{tabular}
\par\smallskip
\begin{minipage}{\columnwidth}
The search has $2+4N$ independent variables, with $n=1,\ldots,N$ for the passive wires. Lengths and positions are normalized by the fixed $\lambda_{\mathrm{ref}}=c/(3.5~\mathrm{GHz})$. The wire radius is fixed at $a_n=0.001\lambda_{\mathrm{ref}}$, with $x_0=\alpha_0=0$ and minimum center spacing $|x_n-x_m|\geq0.02\lambda_{\mathrm{ref}}$ for $n\ne m$.
\end{minipage}
\end{table}

\begin{table}[t]
\caption{Four-Wire ($N=3$) Design at $f_0=3.485$ GHz}
\label{tab:geometry}
\centering
\footnotesize
\setlength{\tabcolsep}{3pt}
\begin{tabular}{@{}crrrrr@{}}
\toprule
Wire $n$ & $l_n/\lambda_{\mathrm{ref}}$ & $x_n/\lambda_{\mathrm{ref}}$ &
$\alpha_n$ (${}^\circ$) & $X_{\mathrm{C},n}(f_0)$ ($\Omega$) & $C_n$ (pF)\\
\midrule
0 & 0.47710 & 0 & 0 & --- & ---\\
1 & 0.58999 & $-0.31360$ & 48.98 & $-164.63$ & 0.27740\\
2 & 0.59608 & $-0.16374$ & $-52.95$ & $-218.40$ & 0.20911\\
3 & 0.60508 & 0.15286 & 51.07 & $-316.13$ & 0.14446\\
\bottomrule
\end{tabular}
\end{table}

\begin{figure}[!t]
\noindent\begin{minipage}{\columnwidth}
\centering
\includegraphics[width=0.48\linewidth]{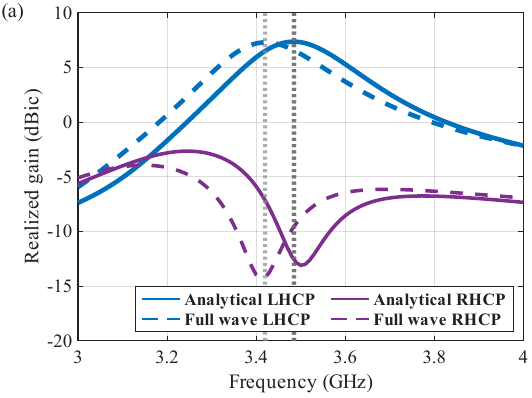}\hspace{0.02\linewidth}
\includegraphics[width=0.48\linewidth]{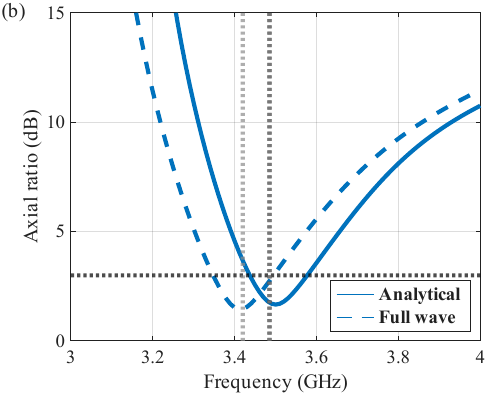}\\[2pt]
\includegraphics[width=0.48\linewidth]{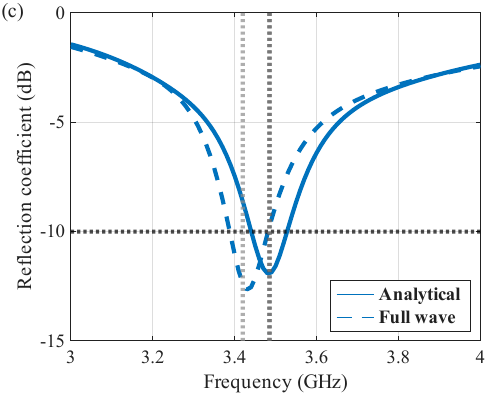}\hspace{0.02\linewidth}
\includegraphics[width=0.48\linewidth]{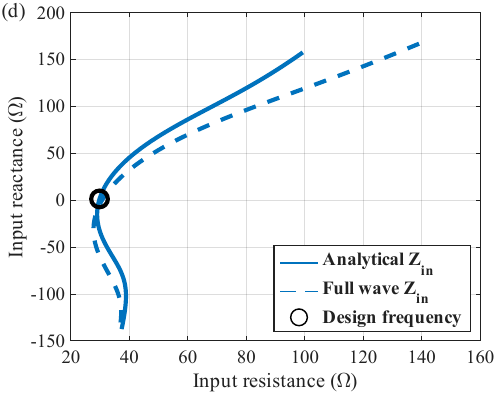}
\caption{Frequency response of the devised four-wire composite antenna of Fig. \ref{fig:geometry}, as analytically predicted (solid) and full-wave simulated (dashed). End-fire (a) LHCP and RHCP realized gains and (b) Axial ratio; (c) Reflection coefficient $S_{11}$; and (d) input-impedance trajectory $Z_{\mathrm{in}}$. Dark (light) gray vertical lines mark the optimal analytical (full-wave) operating frequencies.}
\label{fig:broadband}
\end{minipage}
\par\vspace{8pt}
\noindent\begin{minipage}{\columnwidth}
\centering
\includegraphics[width=0.48\linewidth]{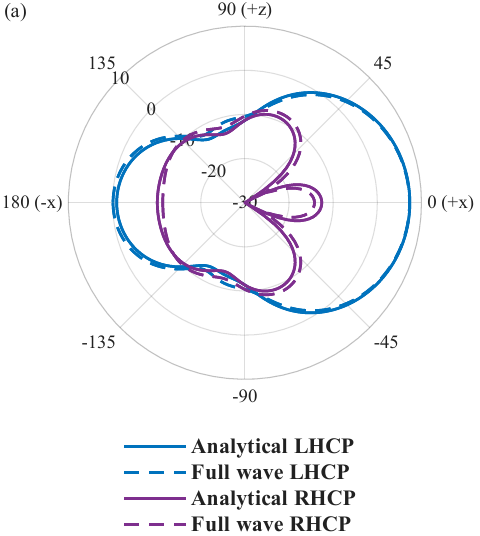}\hspace{0.02\linewidth}
\includegraphics[width=0.48\linewidth]{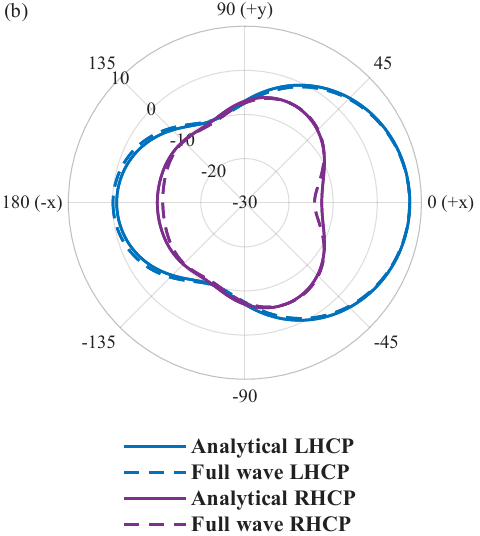}
\caption{LHCP (blue) and RHCP (purple) realized-gain cuts (dBic) for the devised antenna of  Fig. \ref{fig:geometry}: (a) $xz$ plane (E-plane); (b) $xy$ plane (H-plane). Solid (dashed) curves show the analytical (full-wave) predictions at the optimal operating frequency 3.485~GHz (3.420~GHz).}
\label{fig:radiation_patterns}
\end{minipage}
\end{figure}

To validate our scheme, we define and simulate the devised composite (Fig. \ref{fig:geometry}) in a full-wave solver (Ansys HFSS) and record the emerging fields and terminal currents\footnote{The full-wave model uses cylindrical copper wires of radius and driven and passive center gaps of $0.001\lambda_{\mathrm{ref}}=0.0857$~mm. The passive gaps have ideal series capacitive boundaries with the values in Table~\ref{tab:geometry}.}. The resultant antenna parameters as found in these full-wave simulations are compared in Fig.~\ref{fig:broadband} to the analytical predictions, demonstrating the same trends, albeit with a mild frequency shift. In particular, as shown in Fig.~\ref{fig:broadband}(a)-(c), respectively, at the optimal analytical (full-wave) operating point $f_0=$3.485~GHz (3.420~GHz), the antenna features a peak LHCP realized gain of $G_{\mathrm{real},L}(f_0)=$7.37~dBic (7.30~dBic), with $\mathrm{AR}=1.75$~dB (1.46~dB), $S_{11}(f_0)=-11.92$~dB ($-12.39$~dB) and $Z_{\mathrm{in}}=30.00+j3.50~\Omega$ ($30.63+j0.10~\Omega$) . The observed 65 MHz ($\approx 1.9\%$) frequency shift is attributed to the approximated nature of the analytical model, which does not account for finite-radius current-profile variations, local port geometry, and feed-gap capacitance \cite{Orfanidis2016}; these may be mitigated through proper precalibration in future work. Considering the frequency trends reveals that the limiting factor in terms of bandwidth is the impedance matching, leading to an overall operational fractional bandwidth of $2.51\%$ (2.73\%), Fig. ~\ref{fig:broadband}(c).

To further observe the polarization properties of the devised antenna, we plot the corresponding radiation patterns along the E- [Fig.~\ref{fig:radiation_patterns}(a)] and H- [Fig.~\ref{fig:radiation_patterns}(b)] planes, comparing the analytical predictions (solid lines) with full-wave simulations (dashed) in their respective optimal operating frequencies. As can be clearly seen, both plots show the intended directive LHCP end-fire beam, with close agreement between the analytical and full-wave for both LHCP (blue) and RHCP (purple) radiation. The low cross-polarization levels ($<-20$ dB) confirms the success of our proposed synthesis technique, leading to a single-fed distributed antenna made of simple straight (loaded) wires for high-realized-gain CP radiation.

\section{Conclusion}
\label{sec:conclusion}
To conclude, we have proposed and formulated an effective scheme for designing compact single-fed high-realized-gain CP radiators by judicious placement of simple passive straight (loaded) wires around a simple driven dipole. The key for achieving this is the introduced transverse rotation of individual wires in the parasitic composite, orchestrating through mutual coupling the desired polarization state. Augmenting the conventional models to account for these arbitrary wire orientations, we form a reliable analytical framework serving as the basis of an efficient inverse solution. Our results, verified via commercial solvers, showcase the potential of this concept and full-wave-optimization-free synthesis, establishing a versatile foundation for polarization engineering in small-size antennas.

\bibliographystyle{IEEEtran}
\bibliography{references_v04}
\end{document}

%% file: conceptual_array_v04.tex
\begin{tikzpicture}[x={(0.80cm,-0.34cm)},y={(0.72cm,0.38cm)},z={(0cm,0.90cm)},
  >=Latex,font=\footnotesize,
  driven/.style={blue!70!black,line width=2pt},
  loaded/.style={orange!85!black,line width=2pt}]
\draw[->,gray] (-3.6,0,0)--(3.7,0,0) node[right] {$x$};
\draw[->,gray] (0,0,0)--(0,0.9,0) node[right] {$y$};
\draw[->,gray] (0,0,0)--(0,0,2.0) node[above] {$z$};
\draw[driven] (0,0,-1.25)--(0,0,-0.12);
\draw[driven] (0,0,0.12)--(0,0,1.25);
\draw[fill=white,blue!70!black] (0,0,0) circle[radius=0.10cm];
\node[left=4pt,fill=white,inner sep=1pt] at (0,0,-0.3) {$V_0$};
\draw[loaded] (-2.25,{-1.3*sin(38)},{-1.3*cos(38)})--(-2.25,{-0.12*sin(38)},{-0.12*cos(38)});
\draw[loaded] (-2.25,{0.12*sin(38)},{0.12*cos(38)})--(-2.25,{1.3*sin(38)},{1.3*cos(38)});
\node[draw,fill=white,inner sep=1.4pt] at (-2.25,0,0) {};
\node[left=3pt,fill=white,inner sep=1pt] at (-2.25,0,0) {$Z_{\mathrm{L},m}$};
\draw[dashed,gray] (-2.25,0,0)--(-2.25,0,1.65);
\draw plot[domain=0:38,samples=24] (-2.25,{0.66*sin(\x)},{0.66*cos(\x)});
\node[above=2pt] at (-2.25,{0.72*sin(20)},{0.72*cos(20)}) {$\alpha_m$};
\node[above right=1pt] at (-2.4,{1*sin(38)},{1.2*cos(38)}) {$\uv{u}_m$};
\draw[loaded] (2.25,{-1.3*sin(-38)},{-1.3*cos(-38)})--(2.25,{-0.12*sin(-38)},{-0.12*cos(-38)});
\draw[loaded] (2.25,{0.12*sin(-38)},{0.12*cos(-38)})--(2.25,{1.3*sin(-38)},{1.3*cos(-38)});
\node[draw,fill=white,inner sep=1.4pt] at (2.25,0,0) {};
\node[below left=3pt,fill=white,inner sep=1pt] at (2.25,0,0) {$Z_{\mathrm{L},n}$};
\draw[thin,gray] (2.25,{-1.3*sin(-38)},{-1.3*cos(-38)})--(2.25,{-1.3*sin(-38)},{-1.3*cos(-38)+0.85});
\draw[thin,gray] (2.25,{1.3*sin(-38)},{1.3*cos(-38)})--(2.25,{1.3*sin(-38)},{1.3*cos(-38)+0.85});
\draw[<->] (2.25,{-1.3*sin(-38)},{-1.3*cos(-38)+0.85})--(2.25,{1.3*sin(-38)},{1.3*cos(-38)+0.85}) node[midway,above right=2pt] {$l_n$};
\foreach \xpos in {-3.05,-1.05,1.05,3.1}
  \node[fill=white,inner sep=0pt] at (\xpos,0,0) {$\cdots$};
\foreach \xpos in {-2.25,0,2.25}
  \draw[densely dashed,gray] (\xpos,0,-0.08)--(\xpos,0,-1.95);
\draw[<->] (-2.25,0,-1.85)--(0,0,-1.85) node[midway,below,sloped] {$|x_m|$};
\draw[<->] (0,0,-1.85)--(2.25,0,-1.85) node[midway,below,sloped] {$x_n$};
\draw[->,thick] (0.9,0,2.7)--(3.3,0,2.7) node[midway,above,sloped] {End-fire ($+x$)};
\end{tikzpicture}